\documentclass[aps,prl,reprint,amsmath,amssymb,superscriptaddress,floatfix,nobalancelastpage,10pt]{revtex4-2}

\usepackage{graphicx}
\usepackage{bm,bbm}
\usepackage{mathtools}
\usepackage{amsthm}
\usepackage[colorlinks,citecolor=blue,linkcolor=blue,urlcolor=blue]{hyperref}

\newcommand{\Tr}{\operatorname{Tr}}
\newcommand{\Var}{\operatorname{Var}}
\newcommand{\Prob}{\mathbb{P}}

\newcommand{\I}{\mathbb{I}}
\newcommand{\avg}[1]{\langle #1\rangle}
\newcommand{\ket}[1]{\lvert #1\rangle}
\newcommand{\bra}[1]{\langle #1\rvert}
\newcommand{\csch}{\operatorname{csch}}
\newcommand{\artanh}{\operatorname{artanh}}

\hypersetup{
    pdftitle={Chirality Induced Asymmetry in Non-Abelian Spin Transport},
    pdfauthor={Cong Fu, Jincan Chen, Fei Liu, Shanhe Su}
}
\begin{document}

\title{Chirality Induced Asymmetry in Non-Abelian Spin Transport}

\author{Cong Fu}
\affiliation{Department of Physics, Xiamen University, Xiamen 361005, Fujian, China}

\author{Jincan Chen}
\affiliation{Department of Physics, Xiamen University, Xiamen 361005, Fujian, China}

\author{Fei Liu}
\email{feiliu@buaa.edu.cn}
\affiliation{School of Physics, Beihang University, Beijing 100191, China}

\author{Shanhe Su} \email{sushanhe@xmu.edu.cn}
\affiliation{Department of Physics, Xiamen University, Xiamen 361005, Fujian, China}

\begin{abstract}
Chiral interactions can favor directional transport while conserving noncommuting charges, but how this directional bias constrains transfer fluctuations remains unclear. We establish a thermodynamic uncertainty relation for measured charge transfers in chiral systems, incorporating both a non-Abelian readout correction and a transition-asymmetry contribution. We identify chirality as a mechanism that breaks the transpose symmetry of the transition matrix, giving rise to an asymmetry correction beyond the exchange entropy. For noncommuting charges, local measurements can introduce an additional readout correction despite exact conservation of every total charge. These two contributions capture distinct effects of directional dynamics and measurement geometry, and each can be necessary for the validity of the uncertainty relation. Our results connect chiral nonreciprocity and non-Abelian measurement effects within a unified constraint on quantum transport precision.
\end{abstract}

\maketitle
\raggedbottom
\clubpenalties 3 10000 10000 150\relax

\textit{Introduction}.--- Chirality provides a versatile route to controlling energy conversion and transport by selecting a preferred direction of motion or exchange~\cite{qian2025,almanakly2025,zhang2025,li2026}. Recent advances have exploited directional electronic propagation in periodically driven heat engines~\cite{ryu2022}, demonstrated robust chiral heat transport near exceptional points~\cite{Xu2023}, and realized chiral quantum heating and cooling in a trapped ion~\cite{Bu2024}. The observation of a nonlinear thermoelectric Hall response whose sign follows crystal chirality further connects with thermal management and energy harvesting~\cite{nomoto2025}. At the microscopic level, thermally driven phonon angular momentum in chiral crystals~\cite{Ohe2024} and thermoelectric signatures of chiral spin fluctuations in frustrated magnets~\cite{Kolincio2023} reveal routes for coupling thermal and angular-momentum transport. Chiral active materials likewise display tunable transport and interfacial currents~\cite{Bililign2022,Caporusso2024}. These developments motivate understanding how directional dynamics affects the fluctuations that determine the reliability of microscopic transport. In quantum spin systems, scalar chirality offers a particularly instructive setting: it distinguishes opposite cyclic exchanges while preserving every component of the total spin. Such dynamics provide an opportunity to investigate directional transport subject to multiple noncommuting conservation laws.

In thermodynamics, fluctuation relations quantify irreversibility through the statistics of work, heat, and entropy generation~\cite{Jarzynski1997,Crooks1999,Jarzynski2004}, with recent advances resolving topological and coherent contributions to nonequilibrium statistics~\cite{mahault2022,hernandez-gomez2023,onishchenko2024}. Thermodynamic uncertainty relations (TURs) complement this description by linking current precision to dissipation and, more generally, to the distinguishability of trajectory distributions~\cite{Barato2015,Gingrich2016,Timpanaro2019,Salazar2022}. Violations of conventional precision-dissipation bounds in underdamped clocks~\cite{Pietzonka2022} and coherent quantum dynamics~\cite{meier2025} show that their extension requires identifying the relevant dynamical resources. Recent results connect uncertainty bounds to dynamical activity~\cite{hasegawa2023}, thermodynamic geometry~\cite{Wang2024}, current response~\cite{Ptaszy2024}, and quantum transport and trajectory dynamics~\cite{Brandner2025,Van2025}. In particular, Van Vu et al. established precision bounds for general open quantum systems in which a forward-backward asymmetry supplements entropy generation~\cite{Vu2026}. In parallel, non-Abelian transport has revealed that noncommuting conserved charges modify dissipation and distinguish otherwise equivalent notions of entropy generation~\cite{Manzano2022a,Upadhyaya2024}. Scandi and Manzano derived exchange fluctuation relations and a TUR for noncommuting-charge transport, showing that noncommutativity can enhance current precision and reverse currents against their affinities~\cite{Scandi2026}. Rodrigues and Lutz extended thermodynamic laws and fluctuation relations to driven non-Abelian thermal states, identifying additional non-Abelian contributions to energy and entropy balances~\cite{Rodrigues2026}. Together, these developments highlight two distinct ingredients in quantum transport statistics: asymmetry of the dynamics and noncommutativity of the exchanged charges.
\begin{figure}[!t]
    \centering
    \includegraphics[width=0.48\textwidth]{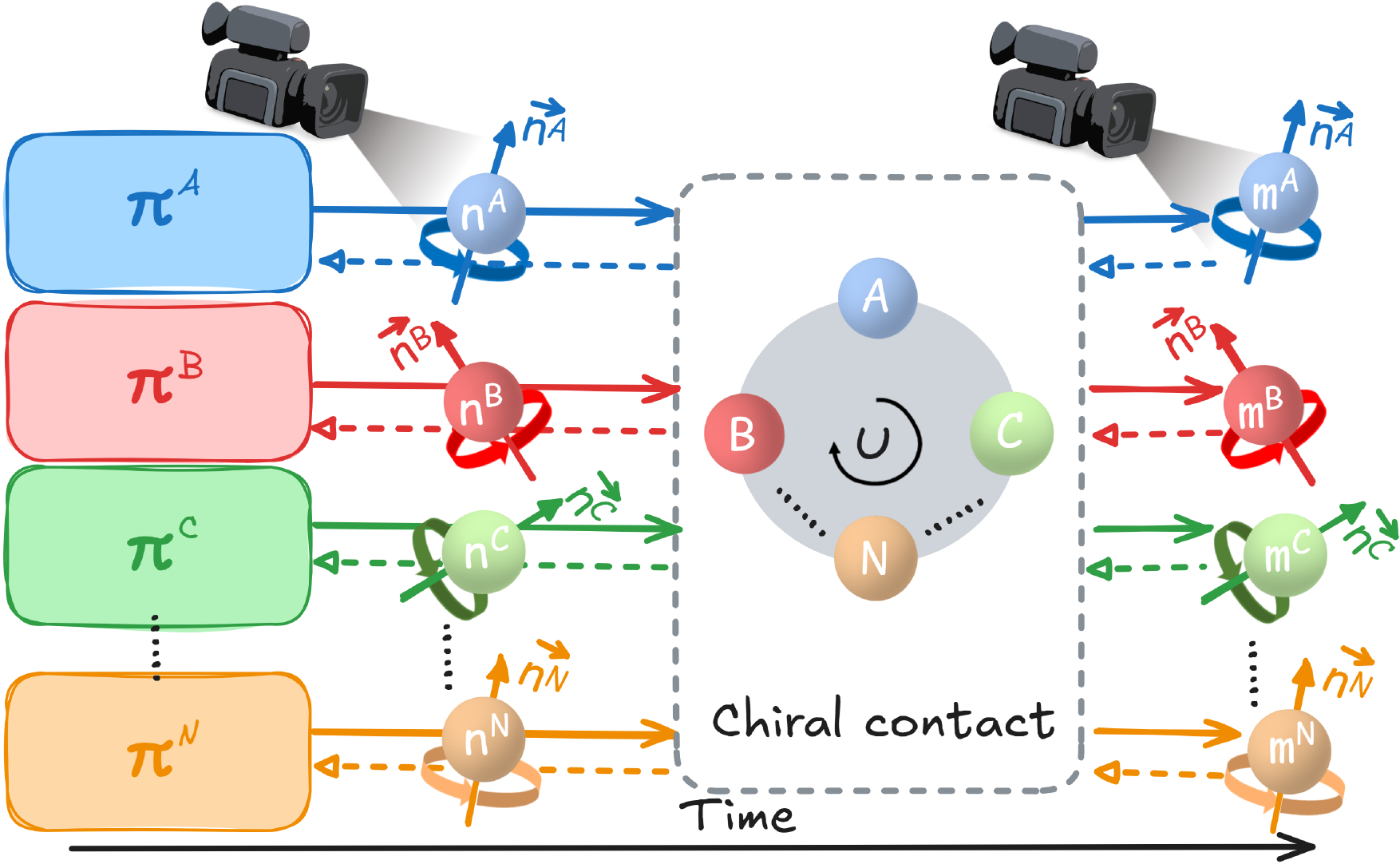}
    \caption{Two-point measurement protocol for chiral spin transport. Each of $N$ reservoirs supplies a spin prepared in a generalized Gibbs state $\pi^r$. The spins jointly evolve under a unitary contact $U$, with measurements performed before and after the contact. The circular arrow indicates the contact chirality.}
    \label{fig:schematic}
\end{figure}

How does chirality constrain the precision of transport when the exchanged charges do not commute? Microscopic reversibility relates forward and backward protocols but allows opposite transitions within a single protocol to have unequal probabilities. Moreover, local measurements cannot simultaneously resolve all noncommuting charges. The inferred transfers can therefore fail to balance on individual trajectories even when the dynamics conserves every total charge.

In this Letter, we address this problem for independently prepared quantum units coupled by a contact that conserves noncommuting total charges. We identify chirality as a mechanism for breaking the transpose symmetry of the transition matrix and separate the resulting transition asymmetry from the non-Abelian readout correction entering the exchange entropy. Applying a sharp trajectory uncertainty relation yields a unified precision bound containing both contributions. An exactly solvable model of scalar-chirality exchange demonstrates that an exchange-entropy-only bound can fail even arbitrarily close to zero driving. With noncollinear preparations, omitting either the readout correction or transition asymmetry can invalidate the bound. Reversing the contact chirality also produces distinct responses of the measured current and readout correction. Our results identify how chiral nonreciprocity and non-Abelian measurement effects jointly determine the thermodynamic constraints on quantum transport precision.

\textit{Setup}.--- To study chirality in non-Abelian spin transport, we consider spin units coupled through many-body interactions. Each unit is initially prepared in a generalized Gibbs state~\cite{Jaynes1957,2Jaynes1957}, yielding the uncorrelated initial state $\rho_0=\bigotimes_r\pi^r$, where $r$ labels the units and
\begin{equation}
    \pi^r=\frac{e^{-\mathcal H^r}}{Z^r}, \qquad \mathcal H^r=\sum_i\lambda_i^r Q_i^r.
    \label{eq:generalized_Gibbs}
\end{equation}
Here, $Z^r=\operatorname{Tr}[e^{-\mathcal H^r}]$ normalizes the state, and $\lambda_i^r$ is the thermodynamic parameter conjugate to the local charge $Q_i^r$. The dimensionless Gibbs generator $\mathcal H^r$ specifies the initial preparation and is distinct from the bare Hamiltonian $H^r$~\cite{Rigol2007,Rigol2009,Croucher2017,murpetit2018}. We allow the local charges to be noncommuting, with $[Q_i^r,Q_j^r]\neq0$ for at least one pair. The states $\pi^r$ are then referred to as non-Abelian thermal states~\cite{yunger2016,Scandi2026}.

During the contact, the composite system evolves unitarily as $\rho_\tau=U(\tau)\rho_0U(\tau)^\dagger$. We require the evolution to conserve each total charge, $Q_i^{\mathrm{tot}}=\sum_rQ_i^r$,
\begin{equation}
    [U(\tau),Q_i^{\mathrm{tot}}]=0 \qquad \text{for all }i.
    \label{eq:charge_conservation}
\end{equation}
The mean transfer of charge $i$ into unit $r$ is $\Delta q_i^r=\operatorname{Tr}[Q_i^r(\rho_\tau-\rho_0)]$, which satisfies $\sum_r\Delta q_i^r=0$. We further require each local charge to be conserved under the free dynamics,
\begin{equation}
    [H^r,Q_i^r]=0 \qquad \text{for all }r,i.
    \label{eq:local_charge_conservation}
\end{equation}
Together, these conditions exclude charge generation by the contact and local charge changes under free evolution, so that charge exchange is driven by differences in $\lambda_i^r$.

Figure~\ref{fig:schematic} illustrates the two-point measurement protocol for $N$ units. For each unit $r$, the local Gibbs generator has eigenstates $\ket{h_{n^r}^r}$ and eigenvalues $h_{n^r}^r$, defined by $\mathcal{H}^r\ket{h_{n^r}^r} =h_{n^r}^r\ket{h_{n^r}^r}$. The composite system is initially measured in the product basis $\ket{h_{\boldsymbol n}} =\bigotimes_r\ket{h_{n^r}^r}$, where $\boldsymbol n=(n^1,\ldots,n^N)$ labels the joint outcome for the $N$ units. The system then evolves under the charge-preserving unitary $U$. We take the interaction Hamiltonian $H_{\mathrm{int}}$ to be constant for $0<t<\tau$ and suddenly switched on and off at the endpoints, with $H_{\mathrm{int}}(0)=H_{\mathrm{int}}(\tau)=0$. A second measurement in the same basis yields $\ket{h_{\boldsymbol m}}$, after which each unit is returned to its original reservoir. The resulting trajectory $\gamma:\boldsymbol n\to\boldsymbol m$~\cite{Scandi2026} has probability
\begin{equation}
    \Prob(\gamma) =p_{\boldsymbol n}T_{\boldsymbol m\boldsymbol n},
    \label{eq:forward_probability}
\end{equation}
where $p_{\boldsymbol n} =\prod_re^{-h_{n^r}^r}/Z^r$, and $T_{\boldsymbol m\boldsymbol n} =\left|\bra{h_{\boldsymbol m}}U \ket{h_{\boldsymbol n}}\right|^2$.

For each trajectory $\gamma$, we assign the change in charge $Q_i^r$ through its expectation values in the initial and final measured states~\cite{Scandi2026,manzano2022},
\begin{equation}
    \Delta Q_i^r =\bra{h_{m^r}^r}Q_i^r\ket{h_{m^r}^r} -\bra{h_{n^r}^r}Q_i^r\ket{h_{n^r}^r}.
    \label{eq:charge_record}
\end{equation}
Since the charges need not commute, states $\ket{h_{n^r}^r}$ are generally not simultaneous eigenstates of all $Q_i^r$. Thus, $\Delta Q_i^r$ represents a charge change inferred from the measurement record through conditional expectation values.

Although Eq.~\eqref{eq:charge_conservation} ensures conservation of each total charge $\sum_r\Delta q_i^r=0$ during the unitary contact, the inferred charge changes need not sum to zero along individual trajectories, i.e., $\sum_r\Delta Q_i^r\neq0$. To make this distinction explicit, we take $A$ as the reference subsystem and introduce the affinities $\delta\lambda_i^r=\lambda_i^r-\lambda_i^A$. Using $\Delta h^r=\sum_i\lambda_i^r\Delta Q_i^r$, we obtain the trajectory identity (see details in Sec.~\hyperref[sm:measured_charges]{S1A} of the Supplemental Material~\cite{SupplementalMaterial}),
\begin{equation}
    \sum_r\Delta h^r=\sigma(\gamma)+\Delta(\gamma),
    \label{eq:conservation_relation}
\end{equation}
where $\Delta h^r=h_{m^r}^r-h_{n^r}^r$, $\sigma(\gamma)=\sum_{r}\sum_i \delta\lambda_i^r\Delta Q_i^r$ pairs the measured charge changes with their conjugate affinities, and $\Delta(\gamma)=\sum_i\lambda_i^A\sum_r\Delta Q_i^r$ accounts for the departure from trajectory-level charge balance. The correction $\Delta(\gamma)$ arises because the local Gibbs eigenstates need not be eigenstates of the individual charges and it does not signify a violation of operator conservation. For commuting charges with $[Q_i^r,Q_j^r]=0$, the measurement basis can be chosen as a simultaneous eigenbasis of all local charges. Operator conservation then enforces $\sum_r\Delta Q_i^r=0$ for every trajectory with nonzero probability, and the correction $\Delta(\gamma)$ vanishes (see details in Secs.~\hyperref[sm:hamiltonian]{S1B} and~\hyperref[sm:conservation]{S1C} of the Supplemental Material~\cite{SupplementalMaterial}).

\textit{Time-reversal symmetry}.--- We distinguish two relative entropies that characterize thermodynamic irreversibility and directional asymmetry, respectively. Both compare forward and backward trajectory probabilities, but differ in whether the endpoint labels are reversed. The physical backward protocol uses $\widetilde U=\Theta U^\dagger\Theta^{-1}$ together with the time-reversed preparation and measurement bases, where $\Theta$ is the antiunitary time-reversal operator~\cite{Campisi2011,manzano2022}.

For the reversed endpoint labels \mbox{$\widetilde\gamma:\boldsymbol m\to\boldsymbol n$}, the conditional transition probability in the backward protocol is $\widetilde T_{\boldsymbol n\boldsymbol m}=|\bra{\Theta h_{\boldsymbol n}}\widetilde U \ket{\Theta h_{\boldsymbol m}}|^2$. Using $\widetilde U=\Theta U^\dagger\Theta^{-1}$ and the antiunitary identity $\langle\Theta a|\Theta b\rangle=\langle b|a\rangle$, we find
\begin{equation}
    \begin{aligned}
        \bra{\Theta h_{\boldsymbol n}} \widetilde U \ket{\Theta h_{\boldsymbol m}} &=\langle U^\dagger h_{\boldsymbol m} |h_{\boldsymbol n}\rangle=\bra{h_{\boldsymbol m}}U\ket{h_{\boldsymbol n}}.
    \end{aligned}
    \label{eq:microreversibility_amplitude}
\end{equation}
Thus, the forward transition and its time-reversed counterpart have identical conditional probabilities, $\widetilde T_{\boldsymbol n\boldsymbol m}=T_{\boldsymbol m\boldsymbol n}$. Importantly, this relation compares different protocols and does not require reciprocity $T_{\boldsymbol m\boldsymbol n}=T_{\boldsymbol n\boldsymbol m}$ within the forward protocol. Since the backward preparation $\widetilde\rho_0=\Theta\rho_0\Theta^{-1}$ assigns weight $p_{\boldsymbol m}$ to $\Theta\ket{h_{\boldsymbol m}}$, the backward trajectory probability is $\widetilde\Prob(\widetilde\gamma) =p_{\boldsymbol m}T_{\boldsymbol m\boldsymbol n}$.

Combining the trajectory probabilities with the Gibbs weights and Eq.~\eqref{eq:forward_probability}, we obtain the relative entropy between the forward and time-reversed trajectory distributions~\cite{Manzano2018},
\begin{equation}
    \begin{aligned}
        \Sigma &\equiv \avg{\ln\frac{\Prob(\gamma)} {\widetilde\Prob(\widetilde\gamma)}}=\avg{\ln\frac{p_{\boldsymbol n}}{p_{\boldsymbol m}}} =\avg{\sigma(\gamma)}+\avg{\Delta(\gamma)} \geq 0.
    \end{aligned}
    \label{eq:trajectory_exchange_entropy}
\end{equation}
Here, $\ln(p_{\boldsymbol n}/p_{\boldsymbol m}) =\sum_r\Delta h^r$ follows from the initial product Gibbs state. Its average quantifies how distinguishable the forward trajectory distribution is from the distribution of time-reversed trajectories in the backward experiment. Although individual trajectories can have $\ln[\Prob(\gamma)/\widetilde\Prob(\widetilde\gamma)]<0$, their average is nonnegative by the positivity of relative entropy. The decomposition in Eq.~\eqref{eq:trajectory_exchange_entropy} separates the affinity-weighted charge-transfer contribution, $\avg{\sigma(\gamma)}$, from the readout correction, $\avg{\Delta(\gamma)}$. Nonnegativity therefore constrains the sum $\avg{\sigma(\gamma)}+\avg{\Delta(\gamma)}$, while $\avg{\sigma(\gamma)}$ alone need not be nonnegative.

The second relative entropy compares the forward and backward probabilities of the same trajectory~\cite{Vu2026},
\begin{equation}
    \Sigma_* \equiv \avg{\ln\frac{\Prob(\gamma)} {\widetilde\Prob(\gamma)}} = \avg{\ln\frac{T_{\boldsymbol m\boldsymbol n}} {T_{\boldsymbol n\boldsymbol m}}}.
    \label{eq:sigma_star}
\end{equation}
For each initial outcome $\boldsymbol n$, the comparison of opposite transitions enters $\Sigma_*$ with weight $p_{\boldsymbol n}$. For strictly positive Gibbs weights, $\Sigma_*=0$ if and only if $T=T^{\mathsf T}$. Depending on the protocol, this asymmetry can arise from coherent quantum dynamics or time-reversal symmetry breaking, including that induced by external magnetic fields~\cite{Vu2026}.

Chiral three-spin interactions can generate nonreciprocal spin transport~\cite{Buccheri2018}. Here we show how this nonreciprocity contributes to $\Sigma_*$ and constrains spin-transfer precision. A chiral contact can assign unequal probabilities to opposite transitions, $T_{\boldsymbol m\boldsymbol n}\neq T_{\boldsymbol n\boldsymbol m}$, yielding a strictly positive $\Sigma_*$. Pinsker's inequality~\cite{rastegin2013,Salazar2024} further gives $\Sigma_* \geq \frac12\sum_{\boldsymbol n}p_{\boldsymbol n}\left( \sum_{\boldsymbol m}\left|T_{\boldsymbol m\boldsymbol n}-T_{\boldsymbol n\boldsymbol m}\right| \right)^2$ (see Sec.~\hyperref[sm:reversals]{S2} of the Supplemental Material~\cite{SupplementalMaterial}). This bound directly relates the asymmetry cost to the directional bias of the transition probabilities. For a fixed initial preparation, any nonzero bias imposes a positive cost, thereby quantifying the contribution of chiral nonreciprocity to the uncertainty relation as discussed below.

\textit{Main results.}--- Having defined the relevant quantities, we now state our main result. For any measured transfer $\phi$ with $\avg{\phi}\neq0$ that is odd under endpoint reversal within the forward protocol, $\phi(\widetilde\gamma)=-\phi(\gamma)$, the trajectory uncertainty relation yields~\cite{Barato2015,Gingrich2016,Horowitz2017,Timpanaro2019,Hasegawa2019,Koyuk2020,Salazar2022,Vu2026},
\begin{equation}
    R\equiv\frac{\Var[\phi]}{\avg{\phi}^2} \geq f(X),\quad X=\avg{\sigma(\gamma)} +\avg{\Delta(\gamma)}+\Sigma_*,
    \label{eq:TUR}
\end{equation}
where $f(x)=\csch^2 z$ and $z=\Phi(x/2)$ is the unique nonnegative solution of $2z\tanh z=x$. The function decreases monotonically, with $f(x)\sim2/x$ for $x\ll1$ and $f(x)\sim4e^{-x}$ for $x\gg1$. For finite $R>0$, the measured relative variance thus sets a lower bound on the total cost,
\begin{equation*}
    X\geq f^{-1}(R)=\frac{2}{\sqrt{1+R}}\, \artanh\!\left(\frac{1}{\sqrt{1+R}}\right).
\end{equation*}
If $f^{-1}(R)>\Sigma$, the observed precision requires a directional asymmetry of at least $f^{-1}(R)-\Sigma$. The derivation of Eq.~\eqref{eq:TUR} is given in Sec.~\hyperref[sm:tur]{S3} of the Supplemental Material~\cite{SupplementalMaterial}.

In Eq.~\eqref{eq:TUR}, the readout correction $\avg{\Delta}$ enters the exchange entropy $\Sigma$, while $\Sigma_*$ measures the asymmetry of opposite transitions within the forward protocol. Since $f$ is decreasing, $\Sigma_*>0$ implies $f(\Sigma+\Sigma_*)<f(\Sigma)$. The chiral contact below illustrates how $R$ can fall below the entropy-only bound $f(\Sigma)$ while satisfying Eq.~\eqref{eq:TUR}. As shown below, chiral interactions generate precisely this transition asymmetry. Equation~\eqref{eq:TUR} thus unifies non-Abelian readout corrections and chirality-induced nonreciprocity within a single constraint on transfer precision.

For $\langle\Delta\rangle=0$, Eq.~\eqref{eq:TUR} recovers the universal precision bound for antisymmetric trajectory observables in open quantum systems derived in Ref.~\cite{Vu2026}, which introduced the forward--backward asymmetry contribution. For reciprocal transition probabilities, $T=T^{\mathsf T}$, this contribution vanishes, i.e., $\Sigma_*=0$, and Eq.~\eqref{eq:TUR} yields $R\geq f(\Sigma)$. This bound is strictly tighter than the exponential TUR of Ref.~\cite{Scandi2026} evaluated at the same mean exchange entropy, since $f(x)>2/(e^x-1)$ for all $x>0$. When both $\langle\Delta\rangle=0$ and $\Sigma_*=0$, we recover the tight exchange fluctuation bound of Ref.~\cite{Timpanaro2019}, with $\Sigma=\langle\sigma\rangle$. Finally, the asymptotic behavior $f(x)\sim2/x$ as $x\to0^+$ reproduces the small-entropy scaling of the conventional steady-state current TUR~\cite{Barato2015,Gingrich2016}.

\textit{Application to chiral three-spin exchange}.---We apply Eqs.~\eqref{eq:trajectory_exchange_entropy}, \eqref{eq:sigma_star}, and \eqref{eq:TUR} to three spin-$1/2$ units labeled by $r=A,B,C$. The conserved charges in Eq.~\eqref{eq:generalized_Gibbs} are the spin components $Q_i^r=S_i^r$, with $i=x,y,z$. The corresponding Gibbs generator is $\mathcal H^r=\boldsymbol\lambda^r\cdot\mathbf S^r$, where $\boldsymbol\lambda^r=(\lambda_x^r,\lambda_y^r,\lambda_z^r)$ and $\mathbf S^r=(S_x^r,S_y^r,S_z^r)$. The spins interact through a scalar chirality contact~\cite{Scarola2004,Ferraz2019,Horner2023},
\begin{equation}
    H_{\mathrm{int}}=\kappa\chi,\qquad \chi=\mathbf S^A\cdot(\mathbf S^B\times\mathbf S^C),
    \label{eq:chiral_H}
\end{equation}
where $\kappa$ is the chiral coupling strength, whose sign determines the chirality of the contact, and $\chi$ is the scalar spin chirality. Rotational invariance ensures conservation of every component of total spin, $[\chi,S_i^{\mathrm{tot}}]=0$, where $S_i^{\mathrm{tot}}=\sum_{r}S_i^r$. Exchanging any two spins reverses the chirality, $P_{rs}\chi P_{rs}^{\dagger}=-\chi$, where $P_{rs}$ swaps units $r$ and $s$. Time reversal also reverses the chirality, $\Theta\chi\Theta^{-1}=-\chi$, because it flips all three spins, $\Theta\mathbf S^r\Theta^{-1}=-\mathbf S^r$. We take the bare local Hamiltonians to be $H^r=\mathbbm{1}^r$, using units in which $\hbar\omega=1$.

\begin{figure}[!t]
    \centering
    \includegraphics[width=\columnwidth]{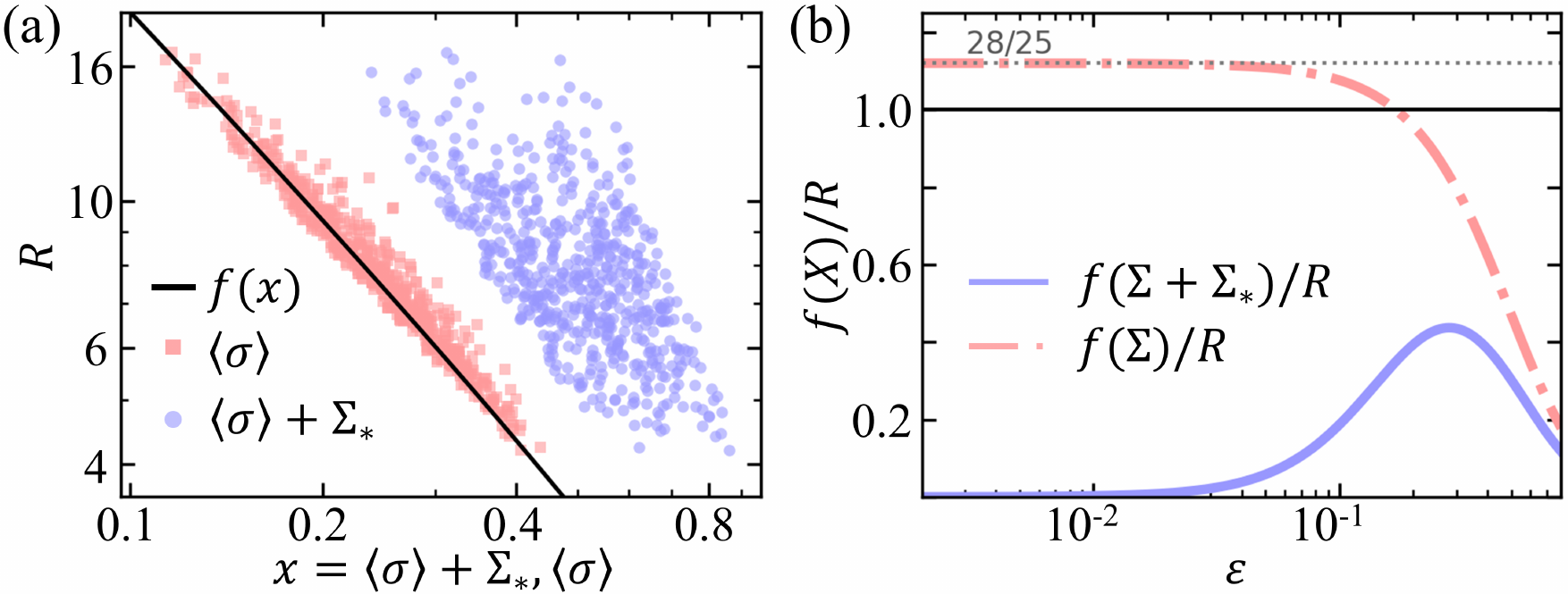}
    \caption{Spin-transfer precision for collinear polarizations. (a) Each $R$ is plotted at $\Sigma+\Sigma_*$ (blue circles) and $\Sigma=\avg{\sigma}$ (red squares). The black curve shows $f(x)$. (b) $f(\Sigma+\Sigma_*)/R$ (blue solid) and $f(\Sigma)/R$ (red dash-dotted) versus driving strength $\epsilon$. Values above $1$ indicate a violation.}
    \label{fig:collinear}
\end{figure}

On a product state $\ket{a,b,c}=\ket{a}_A\otimes\ket{b}_B\otimes\ket{c}_C$, the forward cyclic permutation acts as $P_{\mathrm{cyc}}\ket{a,b,c}=\ket{c,a,b}$ and its inverse as $P_{\mathrm{cyc}}^\dagger\ket{a,b,c}=\ket{b,c,a}$. As $\chi=i(P_{\mathrm{cyc}}-P_{\mathrm{cyc}}^\dagger)/4$, the propagator for a contact of duration $\tau$ takes the following form (see Sec.~\hyperref[sm:cycles]{S4A} of the Supplemental Material~\cite{SupplementalMaterial}),
\begin{equation}
    \begin{aligned}
        U&=c_0\I+c_+P_{\mathrm{cyc}}+c_-P_{\mathrm{cyc}}^\dagger,\\
        c_0&=\frac{1+2\cos\theta}{3},\qquad c_\pm=\frac{1-\cos\theta}{3}\pm\frac{\sin\theta}{\sqrt3},
    \end{aligned}
    \label{eq:chiral_U}
\end{equation}
with $\theta=\sqrt3\kappa\tau/4$ and $\hbar=1$. To illustrate the directional bias, consider the initial state $\ket{\uparrow\downarrow\downarrow}$, with all spins defined along a common quantization axis. Equation~\eqref{eq:chiral_U} gives $U\ket{\uparrow\downarrow\downarrow}=c_0\ket{\uparrow\downarrow\downarrow}+c_+\ket{\downarrow\uparrow\downarrow}+c_-\ket{\downarrow\downarrow\uparrow}$. Thus, the up spin remains at $A$, moves to $B$, or moves to $C$ with conditional probabilities $|c_0|^2$, $q\equiv |c_+|^2$, and $r\equiv |c_-|^2$, respectively. The imbalance between the two transfer directions is $q-r=4(1-\cos\theta)\sin\theta/(3\sqrt3)$, with positive values favoring transfer to $B$ and negative values favoring transfer to $C$. Reversing the coupling, $\kappa\to-\kappa$, sends $\theta\to-\theta$ and interchanges $c_+$ and $c_-$. Consequently, $q$ and $r$ are exchanged, reversing the directional bias.

We first consider initial Gibbs states polarized along the common $z$ axis, $\boldsymbol\lambda^r=(0,0,\beta^r)$, for which the non-Abelian readout correction vanishes, $\Delta(\gamma)=0$. We take the recorded spin transfer $\phi=\Delta S_z^A$, defined in Eq.~\eqref{eq:charge_record}, as the observable in Eq.~\eqref{eq:TUR}. The forward permutation $P_{\mathrm{cyc}}\ket{a,b,c}=\ket{c,a,b}$ maps the spin state initially at $C$ to $A$, whereas its inverse maps the spin state initially at $B$ to $A$. These two contributions carry weights $q$ and $r$, respectively. Let $u^r$ denote the initial mean spin projection along the local measurement axis. For the common $z$ axis, $u^r=\avg{S_z^r(0)}=-\tfrac12\tanh(\beta^r/2)$, and we obtain $\avg{\phi}=q(u^C-u^A)+r(u^B-u^A)$, or equivalently,
\begin{equation}
    \avg{\phi} =\frac{q+r}{2}(u^B+u^C-2u^A) +\frac{q-r}{2}(u^C-u^B).
    \label{eq:chiral_response}
\end{equation}
This expression separates the mean transfer into components that are even and odd under chirality reversal. Reversing $\kappa$ interchanges $q$ and $r$, leaving the first term unchanged and reversing the sign of the second. Thus, a directional bias, $q\neq r$, affects the mean transfer into $A$ when the source spins have different initial polarizations, $u^B\neq u^C$.

For $q\neq r$, the chiral contact can generate unequal probabilities for opposite transitions, making the transition matrix asymmetric, $T_{\boldsymbol m\boldsymbol n}\neq T_{\boldsymbol n\boldsymbol m}$. The fully polarized states, $\ket{\uparrow\uparrow\uparrow}$ and $\ket{\downarrow\downarrow\downarrow}$, remain unchanged under $U$ and therefore do not contribute. For each of the remaining six initial states, the forward and reverse cycles lead to distinct outcomes with probabilities $q$ and $r$. For $q,r>0$, the conditional average in Eq.~\eqref{eq:sigma_star} is therefore $q\ln(q/r)+r\ln(r/q)$ for each of these states. Averaging over the initial preparation gives
\begin{equation}
    \Sigma_*= (1-p_{\uparrow\uparrow\uparrow}-p_{\downarrow\downarrow\downarrow}) (q-r)\ln(q/r),
    \label{eq:chiral_Sigma_star}
\end{equation}
for these collinear preparations. Thus, the directional bias generated by the chiral contact produces a strictly positive asymmetry term whenever $q\neq r$ and the six contributing states have nonzero total population. Reversing $\kappa \to -\kappa$ exchanges $q$ and $r$, reversing the preferred transfer direction while leaving $\Sigma_*$ unchanged. As $\theta\to0$, both $q$ and $r$ vanish with $q/r\to1$, so that $\Sigma_*\to0$. In contrast, as $\theta\to2\pi/3$, we have $q\to1$ and $r\to0$, leading to a divergence of $\Sigma_*$ as the spin exchange becomes unidirectional. At a common affinity, $\beta^A=\beta^B=\beta^C$, the initial state is stationary, so all mean transfers and the exchange entropy vanish. Nevertheless, $\Sigma_*$ can remain positive, reflecting the asymmetry of the transition probabilities even in the absence of a net mean transfer.

Figure~\ref{fig:collinear}(a) demonstrates how chirality-induced transition asymmetry affects spin-transfer precision. For each of 600 contacts, we draw $\beta^A\in[0.3,0.7]$, $\beta^B\in[1.1,1.7]$, $\beta^C\in[1.6,2.2]$, and $\theta\in[2.75,2.95]$ independently and uniformly. The same relative variance $R=\Var[\phi]/\avg{\phi}^2$ is plotted against $\avg{\sigma}+\Sigma_*$ (blue circles) and $\avg{\sigma}$ (red squares). All blue circles lie above the black curve $R=f(x)$, whereas some red squares fall below it, violating the entropy-only bound. Since $\Delta(\gamma)=0$ for collinear polarizations, these violations demonstrate that the asymmetry term $\Sigma_*$, arising from unequal probabilities of opposite transitions, $T_{\boldsymbol m\boldsymbol n}\neq T_{\boldsymbol n\boldsymbol m}$, is necessary to bound spin-transfer precision.

Figure~\ref{fig:collinear}(b) shows that the violation persists in the weak-driving limit. We fix $\theta=\pi/3$, set $(\beta^A,\beta^B,\beta^C)=\epsilon(5,-1,-4)$, and vary $\epsilon$ over 240 logarithmically spaced values in $[0.002,0.8]$. The entropy-only ratio $f(\Sigma)/R$ (red dash-dotted curve) approaches $28/25>1$ as $\epsilon\to0$, as indicated by the gray dotted line. The entropy-only bound thus overestimates the relative variance by $12\%$ in this limit. The full ratio $f(\Sigma+\Sigma_*)/R$ (blue solid curve) remains below unity, consistent with Eq.~\eqref{eq:TUR}. The mean transfer vanishes linearly in $\epsilon$ while its variance approaches $5/18$, so $R$ grows as $\epsilon^{-2}$. In the same limit, $\Sigma$ vanishes as $\epsilon^2$ and $\Sigma_*\to(\ln 2)/2$. The full lower bound therefore stays finite, and the blue curve tends to zero. Section~\hyperref[sm:collinear_weak]{S4B} of the Supplemental Material~\cite{SupplementalMaterial} derives these limits from the first two transfer moments and the weak-driving expansion of $\Sigma$.

\begin{figure}[!t]
    \centering
    \includegraphics[width=\columnwidth]{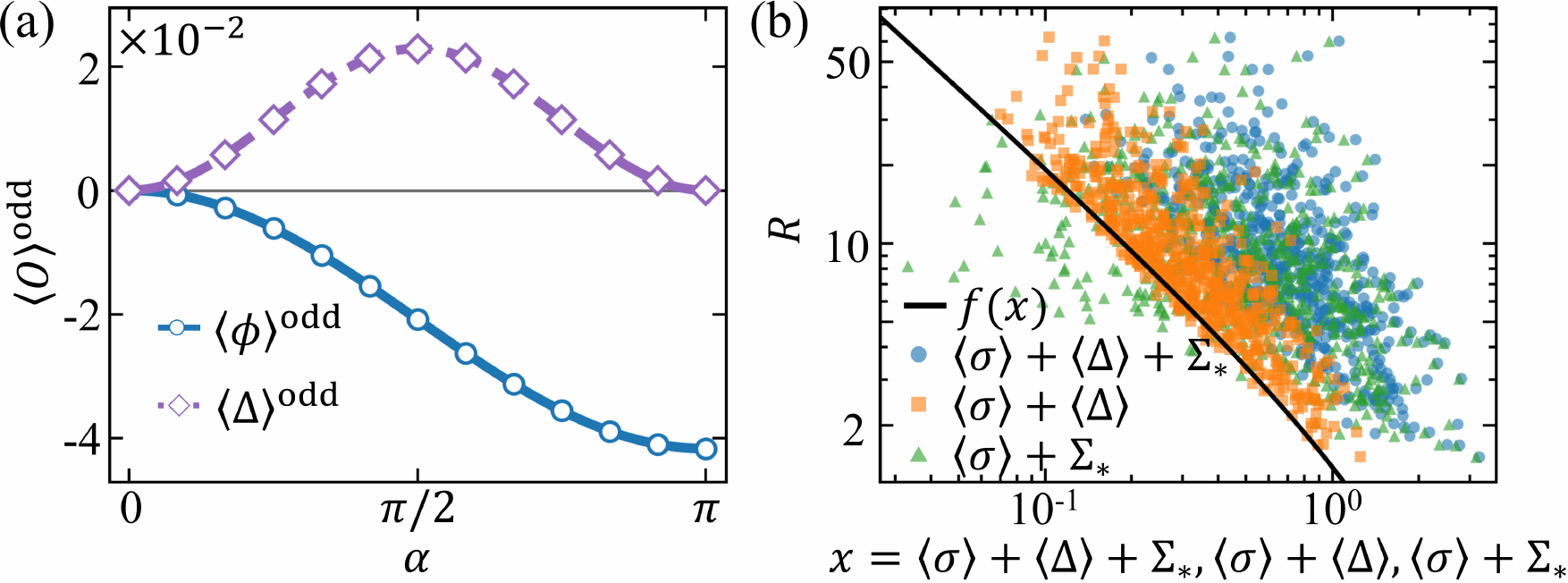}
    \caption{Chirality reversal and spin-transfer precision. (a) Half-differences in mean transfer (circles) and readout correction (diamonds) under $\kappa\to-\kappa$. Lines show the exact dependence on the tilt $\alpha$. (b) Each $R$ is compared with the full bound (blue circles) and bounds omitting $\avg{\Delta}$ (green triangles) or $\Sigma_*$ (orange squares).}
    \label{fig:noncollinear}
\end{figure}

Figure~\ref{fig:noncollinear}(a) shows how the mean spin transfer and the readout correction respond to chirality reversal. We keep the axes at $A$ and $C$ along $z$ and tilt the axis at $B$ by $\alpha$ in the $xz$ plane. We take $\boldsymbol\lambda^r=(0,0,\ell^r)$, for $r=A,C$, and $\boldsymbol\lambda^B=\ell^B(\sin\alpha,0,\cos\alpha)$, with $\ell^A=\ln 3$ and $\ell^B=\ell^C=\ln(5/3)$. For local readings $n^r,m^r=\pm1/2$, Eq.~\eqref{eq:charge_record} gives $\Delta S_z^B=(m^B-n^B)\cos\alpha$. At each of 13 equally spaced tilts $\alpha\in[0,\pi]$, we reverse $\kappa$ at fixed preparation and contact time, taking $\theta$ from $\pi/3$ to $-\pi/3$. For $O=\phi,\Delta$, the half-difference $\avg{O}^{\mathrm{odd}}=(\avg{O}_{\kappa}-\avg{O}_{-\kappa})/2$ isolates the part of the mean that changes sign under this reversal. The initial mean spin along each local measurement axis is $u^r=-\tfrac12\tanh(\ell^r/2)$, giving $u^A=-1/4$ and $u^B=u^C=-1/8$. The corresponding $z$ components at $A$, $B$, and $C$ are $-1/4$, $-\cos\alpha/8$, and $-1/8$, respectively. Reversing $\kappa$ interchanges the weights of the spin contributions from $B$ and $C$ to the mean transfer into $A$. We thus obtain $\avg{\phi}^{\mathrm{odd}}=(q-r)(u^C-u^B\cos\alpha)/2$. With $q-r=1/3$ at $\theta=\pi/3$, this gives $\avg{\phi}^{\mathrm{odd}}=-(1-\cos\alpha)/48$ (blue circles). The readout correction exhibits a different angular dependence, $\avg{\Delta}^{\mathrm{odd}}=(\ln 3)\sin^2\alpha/48$ (purple diamonds). Section~\hyperref[sm:tilt]{S4C} of the Supplemental Material~\cite{SupplementalMaterial} derives both expressions. At $\alpha=\pi$, the axes are again collinear and the correction vanishes. The initial $z$ components at $B$ and $C$ now have opposite signs, and $|\avg{\phi}^{\mathrm{odd}}|$ reaches its maximum.

Figure~\ref{fig:noncollinear}(b) tests Eq.~\eqref{eq:TUR} for 600 contacts with independently tilted polarizations at $B$ and $C$. We take $\boldsymbol\lambda^A=(0,0,\ell^A)$ and $\boldsymbol\lambda^r=\ell^r(\sin\vartheta^r\cos\varphi^r,\sin\vartheta^r\sin\varphi^r,\cos\vartheta^r)$ for $r=B,C$, where $\vartheta^r$ and $\varphi^r$ are the polar and azimuthal angles, respectively, with $\varphi^B=0$. For each contact, we independently and uniformly sample the magnitude $\ell^A\in[0.6,1.4]$, the ratios $\ell^B/\ell^A\in[0.10,0.95]$ and $\ell^C/\ell^A\in[0.05,0.95]$, the polar angles $\vartheta^B\in[0.3,1.7]$ and $\vartheta^C\in[0.9,2.9]$, the azimuthal angle $\varphi^C\in[0.4,2.7]$, and the contact angle $\theta\in[2.35,2.95]$, with all angles in radians. For each contact, the same relative variance $R$ is plotted against $\avg{\sigma}+\avg{\Delta}+\Sigma_*$ (blue circles), $\avg{\sigma}+\Sigma_*$ (green triangles), and $\avg{\sigma}+\avg{\Delta}$ (orange squares). Here, $\avg{\Delta}$ is the full mean readout correction evaluated at the sampled value of $\theta$. All blue circles lie above the black curve $R=f(x)$, consistent with the full bound in Eq.~\eqref{eq:TUR}. By contrast, some green triangles fall below the curve, with $R<f(\avg{\sigma}+\Sigma_*)$, showing that omitting the non-Abelian readout correction $\avg{\Delta}$ can invalidate the bound. Likewise, some orange squares satisfy $R<f(\avg{\sigma}+\avg{\Delta})$, demonstrating that the chirality-induced transition asymmetry $\Sigma_*$ can also be necessary. These violations show that neither contribution can generally be omitted from the bound on spin-transfer precision.

In summary, we have established a TUR for measured charge transfers that incorporates both non-Abelian readout corrections and transition asymmetry. The resulting bound constrains transfer precision through $X=\avg{\sigma}+\avg{\Delta}+\Sigma_*$, combining the measured exchange entropy with the asymmetry of opposite transitions. An exactly solvable three-spin model identifies chiral interactions as a mechanism for generating this asymmetry while conserving every component of the total spin. For collinear polarizations, an entropy-only bound fails even in the weak-driving limit. For noncollinear polarizations, the readout correction and transition asymmetry can each be necessary for the validity of the precision bound. These results connect chirality, noncommuting charges, and transfer fluctuations within a unified framework for quantum transport.

\textit{Acknowledgements}.--- This work has been supported by the National Natural Science Foundation (Grant No. 12675048).

\makeatletter
\addtocontents{toc}{\string\tocdepth@munge}
\makeatother
\newcommand{\SMcitation}{\hyperref[sm:start]{Supplemental Material}}
\AddToHook{env/thebibliography/begin}{\interlinepenalty=10000\relax}
\bibliography{main}
\makeatletter
\addtocontents{toc}{\string\tocdepth@restore}
\makeatother

\onecolumngrid
\clearpage
\setcounter{section}{0}
\setcounter{subsection}{0}
\setcounter{equation}{0}
\setcounter{secnumdepth}{2}
\renewcommand{\thesection}{S\arabic{section}}
\renewcommand{\theequation}{S\arabic{equation}}
\renewcommand{\theHsection}{supp.\arabic{section}}
\renewcommand{\theHequation}{supp.\arabic{equation}}

\pdfbookmark[0]{Supplemental Material}{supplement}
\phantomsection
\label{sm:start}
\begin{center}
  {\large\bfseries Supplemental Material for\\[4pt]
  Chirality Induced Asymmetry in Non-Abelian Spin Transport\par}
\end{center}

\tableofcontents

\setlength{\parskip}{0.4em}
\raggedbottom
\clubpenalty=10000
\widowpenalty=10000
\displaywidowpenalty=10000
\relpenalty=10000
\binoppenalty=10000
\emergencystretch=1em

\section{Derivation and operator forms of the readout correction}
\label{sm:delta_equivalence}

\subsection{Measured charge changes and the readout correction}
\label{sm:measured_charges}

Both measurements use the product eigenbasis $\ket{h_{\boldsymbol n}}=\bigotimes_r\ket{h_{n^r}^r}$ of the local Gibbs generators, with the same basis in each degenerate eigenspace. We extend local operators by the identity on the other units. Dephasing in this basis maps an operator $M$ to
\[
    \mathcal D(M)=\sum_{\boldsymbol n} \bra{h_{\boldsymbol n}}M\ket{h_{\boldsymbol n}}\, \ket{h_{\boldsymbol n}}\bra{h_{\boldsymbol n}}.
\]
This map separates each charge into its diagonal and off-diagonal parts,
\begin{equation}
    Q_{i,\mathrm{diag}}^r=\mathcal D(Q_i^r), \qquad Q_{i,\mathrm{off}}^r=Q_i^r-Q_{i,\mathrm{diag}}^r.
    \label{sm:charge_diagonal_split}
\end{equation}
The inferred charge change depends only on the diagonal part,
\begin{equation}
    \Delta Q_i^r =\bra{h_{\boldsymbol m}}Q_{i,\mathrm{diag}}^r \ket{h_{\boldsymbol m}} -\bra{h_{\boldsymbol n}}Q_{i,\mathrm{diag}}^r \ket{h_{\boldsymbol n}}.
    \label{sm:diagonal_record}
\end{equation}
To relate the mean charge change inferred from the measurement record to the actual mean transfer during the contact, we first determine the marginal probabilities of the initial and final measurement outcomes. For $\gamma:\boldsymbol n\to\boldsymbol m$, we have $\Prob(\gamma)=p_{\boldsymbol n}T_{\boldsymbol m\boldsymbol n}$ with $T_{\boldsymbol m\boldsymbol n}=|\bra{h_{\boldsymbol m}}U\ket{h_{\boldsymbol n}}|^2$. Using $\rho_\tau=U\rho_0U^\dagger$, we sum over the other outcome to obtain
\[
    \begin{aligned}
        \sum_{\boldsymbol m}p_{\boldsymbol n}T_{\boldsymbol m\boldsymbol n} &=p_{\boldsymbol n}\bra{h_{\boldsymbol n}}U^\dagger U\ket{h_{\boldsymbol n}}=p_{\boldsymbol n},\\
        \sum_{\boldsymbol n}p_{\boldsymbol n}T_{\boldsymbol m\boldsymbol n} &=\bra{h_{\boldsymbol m}}U \underbrace{\left(\sum_{\boldsymbol n}p_{\boldsymbol n}\ket{h_{\boldsymbol n}}\bra{h_{\boldsymbol n}}\right)}_{\rho_0} U^\dagger\ket{h_{\boldsymbol m}} =\bra{h_{\boldsymbol m}}\rho_\tau\ket{h_{\boldsymbol m}}.
    \end{aligned}
\]
In Eq.~\eqref{sm:diagonal_record}, the final and initial terms depend only on $\boldsymbol m$ and $\boldsymbol n$, respectively. Using the two marginals, we obtain
\[
    \begin{aligned}
        \avg{\Delta Q_i^r} &=\sum_\gamma\Prob(\gamma)\Delta Q_i^r\\
        &=\sum_{\boldsymbol m}\bra{h_{\boldsymbol m}}\rho_\tau\ket{h_{\boldsymbol m}} \bra{h_{\boldsymbol m}}Q_{i,\mathrm{diag}}^r\ket{h_{\boldsymbol m}} -\sum_{\boldsymbol n}p_{\boldsymbol n} \bra{h_{\boldsymbol n}}Q_{i,\mathrm{diag}}^r\ket{h_{\boldsymbol n}}\\
        &=\Tr\!\left[Q_{i,\mathrm{diag}}^r(\rho_\tau-\rho_0)\right] =\Tr\!\left[Q_i^r\bigl(\mathcal D(\rho_\tau)-\rho_0\bigr)\right].
    \end{aligned}
\]
Only diagonal entries of $\rho_\tau$ contribute to the first trace because $Q_{i,\mathrm{diag}}^r$ is diagonal. For the last equality we used $\Tr[\mathcal D(M)\rho]=\Tr[M\mathcal D(\rho)]$ and $\mathcal D(\rho_0)=\rho_0$, since the initial state is diagonal in the measurement basis.

Since $\mathcal H^r=\sum_i\lambda_i^r Q_i^r$, the measured eigenvalue change is $\Delta h^r=\sum_i\lambda_i^r\Delta Q_i^r$. Taking $A$ as the reference and writing $\delta\lambda_i^r=\lambda_i^r-\lambda_i^A$, we obtain
\begin{equation}
    \begin{aligned}
        \sum_r\Delta h^r &=\sum_{r,i}\lambda_i^r\Delta Q_i^r\\
        &=\underbrace{\sum_{r\ne A}\sum_i \delta\lambda_i^r\Delta Q_i^r}_{\sigma(\gamma)} +\underbrace{\sum_i\lambda_i^A \sum_r\Delta Q_i^r}_{\Delta(\gamma)}.
    \end{aligned}
    \label{sm:endpoint_decomposition}
\end{equation}
The mean transfer during the contact is $\Delta q_i^r=\Tr[Q_i^r(\rho_\tau-\rho_0)]$. Conservation of $Q_i^{\mathrm{tot}}=\sum_r Q_i^r$ implies $\sum_r\Delta q_i^r=0$. Averaging the correction in Eq.~\eqref{sm:endpoint_decomposition} and subtracting this zero sum gives
\[
    \avg{\Delta} =\sum_i\lambda_i^A\sum_r\bigl(\avg{\Delta Q_i^r}-\Delta q_i^r\bigr) =\sum_i\lambda_i^A\Tr\!\left[Q_i^{\mathrm{tot}} \bigl(\mathcal D(\rho_\tau)-\rho_\tau\bigr)\right].
\]
The mean correction thus comes from dephasing in the final measurement.

To relate the correction on each trajectory to charge conservation, let $M$ commute with every $Q_i^{\mathrm{tot}}$. Then
\[
    G=\sum_r\mathcal H^r =\sum_i\lambda_i^A Q_i^{\mathrm{tot}} +\sum_{r\ne A}\sum_i\delta\lambda_i^r Q_i^r, \qquad [G,M]=\sum_{r\ne A}\sum_i\delta\lambda_i^r[Q_i^r,M].
\]
For any operator $D$ diagonal in the measurement basis,
\begin{equation}
    [D,M]_{\boldsymbol m\boldsymbol n} =(D_{\boldsymbol m\boldsymbol m}-D_{\boldsymbol n\boldsymbol n}) M_{\boldsymbol m\boldsymbol n}, \qquad M_{\boldsymbol m\boldsymbol n} =\bra{h_{\boldsymbol m}}M\ket{h_{\boldsymbol n}}.
    \label{sm:diagonal_commutator_element}
\end{equation}
Applying Eq.~\eqref{sm:diagonal_commutator_element} to $G$ and to the diagonal part of each charge gives
\[
    \underbrace{\left(\sum_r\Delta h^r\right)}_{\sigma(\gamma)+\Delta(\gamma)} M_{\boldsymbol m\boldsymbol n} =\sigma(\gamma)M_{\boldsymbol m\boldsymbol n} +\sum_{r\ne A}\sum_i\delta\lambda_i^r[Q_{i,\mathrm{off}}^r,M]_{\boldsymbol m\boldsymbol n}.
\]
Cancelling the terms proportional to $\sigma(\gamma)$ yields
\begin{equation}
    \Delta(\gamma) \bra{h_{\boldsymbol m}}M\ket{h_{\boldsymbol n}} = \sum_{r\ne A}\sum_i\delta\lambda_i^r \bra{h_{\boldsymbol m}} [Q_{i,\mathrm{off}}^r,M] \ket{h_{\boldsymbol n}}.
    \label{sm:delta_undivided}
\end{equation}
This identity also holds for $M_{\boldsymbol m\boldsymbol n}=0$. For $M=U$, every trajectory with $\Prob(\gamma)>0$ has $U_{\boldsymbol m\boldsymbol n}\ne0$, so division gives
\begin{equation}
    \Delta(\gamma) =\sum_{r\ne A}\sum_i\delta\lambda_i^r \frac{\bra{h_{\boldsymbol m}} [Q_{i,\mathrm{off}}^r,U] \ket{h_{\boldsymbol n}}}{\bra{h_{\boldsymbol m}}U\ket{h_{\boldsymbol n}}}.
    \label{sm:delta_U}
\end{equation}
Equation~\eqref{sm:delta_U} applies to these trajectories at any $\tau$ for which $U(\tau)$ conserves every total charge.

\subsection{Hamiltonian formulation and choice of reference}
\label{sm:hamiltonian}

For $M=H_{\mathrm{int}}$, we assume $[H_{\mathrm{int}},Q_i^{\mathrm{tot}}]=0$ for every $i$. This holds for $H_{\mathrm{int}}=\kappa\chi$ but does not follow from charge conservation by $U(\tau)$ at a single time.

Let $\boldsymbol m[r:k]$ denote $\boldsymbol m$ with $m^r$ replaced by $k$, and similarly for $\boldsymbol n[r:k]$. Inserting the product basis into the commutator in Eq.~\eqref{sm:delta_undivided} gives
\[
    [Q_{i,\mathrm{off}}^r,M]_{\boldsymbol m\boldsymbol n} =\sum_{k\ne m^r}\bra{h_{m^r}^r}Q_i^r\ket{h_k^r} M_{\boldsymbol m[r:k],\boldsymbol n} -\sum_{k\ne n^r} M_{\boldsymbol m,\boldsymbol n[r:k]} \bra{h_k^r}Q_i^r\ket{h_{n^r}^r}.
\]
Locality fixes the labels outside $r$, and the off-diagonal part excludes the unchanged local label. For $(H_{\mathrm{int}})_{\boldsymbol m\boldsymbol n}\ne0$, Eq.~\eqref{sm:delta_undivided} therefore gives
\begin{equation}
    \begin{aligned}
        \Delta(\gamma) =\sum_{r\ne A}\sum_i\delta\lambda_i^r \Bigg[&\sum_{k\ne m^r} \bra{h_{m^r}^r}Q_i^r\ket{h_k^r} \frac{(H_{\mathrm{int}})_{\boldsymbol m[r:k],\boldsymbol n}} {(H_{\mathrm{int}})_{\boldsymbol m\boldsymbol n}}\\
        &-\sum_{k\ne n^r} \bra{h_k^r}Q_i^r\ket{h_{n^r}^r} \frac{(H_{\mathrm{int}})_{\boldsymbol m,\boldsymbol n[r:k]}} {(H_{\mathrm{int}})_{\boldsymbol m\boldsymbol n}} \Bigg].
    \end{aligned}
    \label{sm:delta_H_expanded}
\end{equation}
For two reservoirs, Ref.~\cite{Scandi2026} takes $B$ as the reference. The sum in Eq.~\eqref{sm:delta_H_expanded} then runs over $r\ne B$ with affinities $\lambda_i^r-\lambda_i^B$, leaving only $r=A$. With $\boldsymbol n=(n,\nu)$ and $\boldsymbol m=(m,\mu)$, this gives Eq.~(6) of Ref.~\cite{Scandi2026}. Writing $\Delta_B(\gamma)=\sum_i\lambda_i^B(\Delta Q_i^A+\Delta Q_i^B)$, we have
\begin{equation}
    \Delta_B(\gamma)-\Delta(\gamma) =\sum_i(\lambda_i^B-\lambda_i^A)(\Delta Q_i^A+\Delta Q_i^B).
    \label{sm:reference_change}
\end{equation}
The affinity term changes by the opposite amount, leaving $\sigma(\gamma)+\Delta(\gamma)=\sum_r\Delta h^r$ invariant.

\subsection{Charge conservation and the validity of the two representations}
\label{sm:conservation}

Taking a matrix element of $[Q_i^{\mathrm{tot}},U]=0$ and using Eqs.~\eqref{sm:charge_diagonal_split} and \eqref{sm:diagonal_commutator_element} gives
\[
    \left(\sum_r\Delta Q_i^r\right) \bra{h_{\boldsymbol m}}U\ket{h_{\boldsymbol n}} =-\sum_r\bra{h_{\boldsymbol m}} [Q_{i,\mathrm{off}}^r,U]\ket{h_{\boldsymbol n}}.
\]
For commuting local charges, choose a common eigenbasis even within degenerate Gibbs eigenspaces. Then $Q_{i,\mathrm{off}}^r=0$, so $U_{\boldsymbol m\boldsymbol n}\ne0$ implies $\sum_r\Delta Q_i^r=0$ for every $i$ and hence $\Delta(\gamma)=0$. For noncommuting charges, the right side can be nonzero despite exact conservation. If all spins are measured along a common axis, the recorded component along that axis is still conserved and $\Delta(\gamma)=0$.

Equations~\eqref{sm:delta_U} and \eqref{sm:delta_H_expanded} give the same real endpoint correction wherever their denominators are nonzero. From Eq.~\eqref{sm:endpoint_decomposition} we also have $\Delta(\widetilde\gamma)=-\Delta(\gamma)$, even if the swapped trajectory has zero probability.

The condition $(H_{\mathrm{int}})_{\boldsymbol m\boldsymbol n}\ne0$ also appears before Eq.~(S4) in the Supplemental Material of Ref.~\cite{Scandi2026}. Higher powers of $H_{\mathrm{int}}$ can connect endpoints even when this matrix element vanishes. In Fig.~\ref{fig:noncollinear}(a), $A,C$ are measured along $z$ and $B$ at a tilt $\alpha$. For $\gamma:(+,-,+)\to(+,+,+)$, with $\pm$ denoting $\pm1/2$, only $B$ changes. Hence $\Delta S_z^B=\cos\alpha$ and $\Delta(\gamma)=\ell^A\cos\alpha$. The spinors at $B$ are
\[
    \ket{+}_B=\cos(\alpha/2)\ket{\uparrow}+\sin(\alpha/2)\ket{\downarrow}, \qquad \ket{-}_B=-\sin(\alpha/2)\ket{\uparrow}+\cos(\alpha/2)\ket{\downarrow}.
\]
The identity has zero amplitude, and both cycles have matrix element $\langle +_B|\uparrow\rangle\langle\uparrow|-_B\rangle=-\tfrac12\sin\alpha$. They cancel in $\chi=i(P_{\mathrm{cyc}}-P_{\mathrm{cyc}}^\dagger)/4$ but enter $U$ with weight $c_++c_-$. Equations~\eqref{sm:cycle_chirality} and \eqref{sm:propagator} give
\begin{equation}
    \bra{h_{\boldsymbol m}}H_{\mathrm{int}}\ket{h_{\boldsymbol n}}=0, \qquad \bra{h_{\boldsymbol m}}U\ket{h_{\boldsymbol n}} =-\frac{1-\cos\theta}{3}\sin\alpha, \qquad T_{\boldsymbol m\boldsymbol n}=\frac{(1-\cos\theta)^2}{9}\sin^2\alpha.
    \label{sm:zero_H_example}
\end{equation}
For $0<\alpha<\pi$ and $\cos\theta\ne1$, Eq.~\eqref{sm:delta_U} applies while Eq.~\eqref{sm:delta_H_expanded} is undefined. At $\alpha=\pi/2$ the correction vanishes despite the positive transition probability. At $\alpha=\theta=\pi/3$ and $\ell^A=\ln3$, we obtain $T_{\boldsymbol m\boldsymbol n}=1/48$ and $\Delta(\gamma)=(\ln3)/2$.

\section{Physical time reversal and reversal of endpoint labels}
\label{sm:reversals}

Use $\gamma:\boldsymbol n\to\boldsymbol m$ and $\widetilde\gamma:\boldsymbol m\to\boldsymbol n$ for the two orders of the endpoint labels. The forward probability is $\Prob(\gamma)=p_{\boldsymbol n}T_{\boldsymbol m\boldsymbol n}$. The column and row sums of $T$ are one by $U^\dagger U=\I$ and $UU^\dagger=\I$, respectively.

The backward experiment starts from $\widetilde\rho_0=\Theta\rho_0\Theta^{-1}$, uses the basis $\Theta\ket{h_{\boldsymbol n}}$, and evolves with $\widetilde U=\Theta U^\dagger\Theta^{-1}$. The initial weights remain $p_{\boldsymbol n}$. Since $\langle\Theta a|\Theta b\rangle=\langle b|a\rangle$, we have
\begin{equation}
    \widetilde T_{\boldsymbol n\boldsymbol m} =\left|\bra{\Theta h_{\boldsymbol n}}\widetilde U \ket{\Theta h_{\boldsymbol m}}\right|^2 =\left|\langle U^\dagger h_{\boldsymbol m}|h_{\boldsymbol n}\rangle\right|^2 =\left|\bra{h_{\boldsymbol m}}U \ket{h_{\boldsymbol n}}\right|^2 =T_{\boldsymbol m\boldsymbol n}.
    \label{sm:microreversibility}
\end{equation}
Using the same endpoint labels in each experiment's own basis, the four relevant probabilities are therefore
\begin{equation}
    \begin{array}{ll}
        \Prob(\gamma)=p_{\boldsymbol n}T_{\boldsymbol m\boldsymbol n}, &\Prob(\widetilde\gamma)=p_{\boldsymbol m}T_{\boldsymbol n\boldsymbol m},\\[2pt]
        \widetilde\Prob(\gamma)=p_{\boldsymbol n}T_{\boldsymbol n\boldsymbol m}, &\widetilde\Prob(\widetilde\gamma)=p_{\boldsymbol m}T_{\boldsymbol m\boldsymbol n}.
    \end{array}
    \label{sm:four_probabilities}
\end{equation}
For finite Gibbs parameters, $p_{\boldsymbol n}>0$ and $p_{\boldsymbol n}/p_{\boldsymbol m}=\exp(\sum_r\Delta h^r)$ because the partition functions cancel. We evaluate log ratios only for $\Prob(\gamma)>0$ and assign $+\infty$ to a log ratio with a vanishing denominator. The common factor $T_{\boldsymbol m\boldsymbol n}>0$ cancels in the first ratio below, giving
\begin{equation}
    \sum_r\Delta h^r=\ln\frac{\Prob(\gamma)}{\widetilde\Prob(\widetilde\gamma)} =\ln\frac{p_{\boldsymbol n}}{p_{\boldsymbol m}},\qquad \ln\frac{\Prob(\gamma)}{\Prob(\widetilde\gamma)} =\sum_r\Delta h^r+\ln\frac{T_{\boldsymbol m\boldsymbol n}} {T_{\boldsymbol n\boldsymbol m}}.
    \label{sm:two_ratios}
\end{equation}
In the second ratio, the extra term satisfies
\[
    \ln\frac{T_{\boldsymbol m\boldsymbol n}}{T_{\boldsymbol n\boldsymbol m}} =\ln\frac{p_{\boldsymbol n}T_{\boldsymbol m\boldsymbol n}}{p_{\boldsymbol n}T_{\boldsymbol n\boldsymbol m}} =\ln\frac{\Prob(\gamma)}{\widetilde\Prob(\gamma)}.
\]
We use $D(P\Vert Q)=\sum_{j:P_j>0}P_j\ln(P_j/Q_j)$, with value $+\infty$ if any $P_j>0$ has $Q_j=0$. Averaging with the forward weights and using Eq.~\eqref{sm:endpoint_decomposition} yields
\begin{align}
    \Sigma&=\left\langle\ln\frac{\Prob(\gamma)}{\widetilde\Prob(\widetilde\gamma)}\right\rangle =\avg{\sigma(\gamma)}+\avg{\Delta(\gamma)}, \label{sm:entropy_comparison}\\[3pt]
    \Sigma_*&=\left\langle\ln\frac{\Prob(\gamma)}{\widetilde\Prob(\gamma)}\right\rangle =\sum_{\boldsymbol n}p_{\boldsymbol n} \sum_{\boldsymbol m:T_{\boldsymbol m\boldsymbol n}>0} T_{\boldsymbol m\boldsymbol n}\ln\frac{T_{\boldsymbol m\boldsymbol n}}{T_{\boldsymbol n\boldsymbol m}} =\sum_{\boldsymbol n}p_{\boldsymbol n} D\!\left(T_{\cdot\boldsymbol n}\Vert T_{\boldsymbol n\cdot}\right), \label{sm:directional_comparison}\\[3pt]
    X&=\left\langle\ln\frac{\Prob(\gamma)}{\Prob(\widetilde\gamma)}\right\rangle =\Sigma+\Sigma_*.
    \label{sm:endpoint_comparison}
\end{align}
The denominators in Eqs.~\eqref{sm:entropy_comparison} and \eqref{sm:directional_comparison} refer to the backward experiment. In Eq.~\eqref{sm:endpoint_comparison}, both probabilities refer to the forward experiment. Each term in Eq.~\eqref{sm:directional_comparison} compares one column of $T$ with the corresponding row. Since relative entropy vanishes only for identical distributions and all $p_{\boldsymbol n}>0$, $\Sigma_*=0$ if and only if $T=T^{\mathsf T}$.

If $T_{\boldsymbol m\boldsymbol n}>0$ but $T_{\boldsymbol n\boldsymbol m}=0$ within the forward protocol, then $X=\Sigma_*=+\infty$. Since $\lim_{x\to\infty}f(x)=0$, the bound reduces to $R\geq0$ whenever $\avg{\phi}\ne0$.

For example, at $\theta=2\pi/3$ the chiral contact implements $P_{\mathrm{cyc}}$ up to a global phase [Eq.~\eqref{sm:propagator}]. In the common $z$ basis, $\ket{\uparrow\downarrow\downarrow}\to\ket{\downarrow\uparrow\downarrow}$ then has unit conditional probability. Exchanging the endpoints gives zero probability in the same experiment, whereas the physical backward experiment gives unit conditional probability by Eq.~\eqref{sm:microreversibility}.

For scalar spin chirality, $\Theta\chi\Theta^{-1}=-\chi$, so the physical backward experiment reverses $\kappa$ and transforms both the preparation and the readout. In Fig.~\ref{fig:noncollinear}(a) we reverse only $\kappa$, keeping the preparation, readout, and contact time fixed.

Each row and column of $T$ is normalized. Pinsker's inequality with natural logarithms applied to Eq.~\eqref{sm:directional_comparison} yields
\[
    \Sigma_*\geq\frac12\sum_{\boldsymbol n}p_{\boldsymbol n} \left(\sum_{\boldsymbol m} |T_{\boldsymbol m\boldsymbol n}-T_{\boldsymbol n\boldsymbol m}|\right)^2.
\]

\section{Derivation of the trajectory uncertainty relation}
\label{sm:tur}

Let $\phi(\widetilde\gamma)=-\phi(\gamma)$ under endpoint reversal within the forward protocol~\cite{Timpanaro2019,Salazar2022,Vu2026}, with $\avg{\phi}\ne0$ and $\avg{\phi^2}<\infty$. We consider $X<\infty$, since Sec.~\hyperref[sm:reversals]{S2} covers the infinite case.

Write $a(\gamma)=\Prob(\gamma)+\Prob(\widetilde\gamma)$. We sum over the ordered trajectories with $a(\gamma)>0$, so $\sum_\gamma a(\gamma)/2=1$. Relabeling $\gamma\leftrightarrow\widetilde\gamma$ in $\avg{\phi}$ changes the sign of $\phi$ and leaves $\phi^2$ unchanged. Averaging each sum with its relabeled form gives
\begin{equation}
    \avg{\phi}=\frac12\sum_\gamma\phi(\gamma) [\Prob(\gamma)-\Prob(\widetilde\gamma)], \qquad \avg{\phi^2}=\frac12\sum_\gamma\phi(\gamma)^2 a(\gamma).
    \label{sm:paired_moments}
\end{equation}
Applying the Cauchy--Schwarz inequality to $\phi(\gamma)\sqrt{a(\gamma)}$ and $[\Prob(\gamma)-\Prob(\widetilde\gamma)]/\sqrt{a(\gamma)}$ gives
\begin{equation}
    \avg{\phi}^2\leq\ell\,\avg{\phi^2}, \qquad \ell=\frac12\sum_\gamma \frac{[\Prob(\gamma)-\Prob(\widetilde\gamma)]^2}{a(\gamma)}.
    \label{sm:pair_weights}
\end{equation}
The nonzero mean implies $\ell>0$. Since $X$ is finite, both probabilities in each retained pair are positive. Hence $|\Prob(\gamma)-\Prob(\widetilde\gamma)|<a(\gamma)$ and $\ell<\sum_\gamma a(\gamma)/2=1$. Dividing Eq.~\eqref{sm:pair_weights} by $\ell\avg{\phi}^2$ gives $1+R=\avg{\phi^2}/\avg{\phi}^2\geq\ell^{-1}$.

Relabeling the sum for $X$ in Eq.~\eqref{sm:endpoint_comparison} reverses the sign of the logarithm. Averaging the two forms yields
\[
    X=\frac12\sum_\gamma [\Prob(\gamma)-\Prob(\widetilde\gamma)]\ln\frac{\Prob(\gamma)}{\Prob(\widetilde\gamma)}.
\]
Define $h(t)=\sqrt t\,\artanh\sqrt t=\sum_{k=0}^\infty t^{k+1}/(2k+1)$ for $0\leq t<1$. The series shows that $h$ is increasing and convex. For any $p,q>0$, the identity $\ln(p/q)=2\artanh[(p-q)/(p+q)]$ and oddness of $\artanh$ give
\[
    \frac{p-q}{2}\ln\frac pq =(p+q)\,h\!\left(\frac{(p-q)^2}{(p+q)^2}\right).
\]
With $p=\Prob(\gamma)$ and $q=\Prob(\widetilde\gamma)$, the average of the argument of $h$ with weights $a(\gamma)/2$ is precisely $\ell$ in Eq.~\eqref{sm:pair_weights}. Jensen's inequality then yields
\begin{equation}
    \frac X2 =\sum_\gamma\frac{a(\gamma)}2\, h\!\left(\frac{[\Prob(\gamma)-\Prob(\widetilde\gamma)]^2}{a(\gamma)^2}\right) \geq h(\ell)=\sqrt\ell\,\artanh\sqrt\ell.
    \label{sm:paired_jensen}
\end{equation}
Let $z=\Phi(X/2)$ solve $2z\tanh z=X$ for $z\geq0$. Since $h(\tanh^2 z)=z\tanh z=X/2$, monotonicity of $h$ gives $\ell\leq\tanh^2z$. Using $1/\tanh^2 z-1=\csch^2z$ gives Eq.~\eqref{eq:TUR} of the main text,
\begin{equation}
    R\equiv\frac{\Var[\phi]}{\avg{\phi}^2} \geq\ell^{-1}-1\geq\csch^2 z=f(X), \qquad X=\avg{\sigma(\gamma)}+\avg{\Delta(\gamma)}+\Sigma_*.
    \label{sm:tur_result}
\end{equation}
Since $\ell\geq1/(1+R)$ and $h$ is increasing, Eq.~\eqref{sm:paired_jensen} also gives the inverse bound for $R>0$,
\[
    X\geq 2h\!\left(\frac{1}{1+R}\right) =\frac{2}{\sqrt{1+R}}\artanh\!\left(\frac{1}{\sqrt{1+R}}\right) =f^{-1}(R).
\]
At $X=0$ the two distributions in Eq.~\eqref{sm:endpoint_comparison} coincide. Equation~\eqref{sm:paired_moments} then forces $\avg{\phi}=0$, so $R$ is undefined.

For $x=2z\tanh z\to0^+$, expanding $\tanh z$ gives $x=2z^2-2z^4/3+O(z^6)$ and hence $z^2=x/2+x^2/12+O(x^3)$. Substitution into $\csch^2z=z^{-2}-1/3+O(z^2)$ yields $f(x)=2/x-2/3+O(x)$, as used in Sec.~\hyperref[sm:collinear_weak]{S4B}. For large $x$, $x=2z+O(ze^{-2z})$ gives $f(x)\sim4e^{-x}$.

For completeness, $f(x)>2/(e^x-1)$ for $x>0$ is equivalent to $2z\tanh z>\ln\cosh(2z)$ since $1+2\sinh^2z=\cosh(2z)$. Both sides vanish at $z=0$, and the derivative of their difference is $[2z-\tanh(2z)]/\cosh^2z>0$ for $z>0$.

\section{Chiral three-spin dynamics and transfer statistics}
\label{sm:spin_dynamics}

\subsection{Cyclic permutations and the exact propagator}
\label{sm:cycles}

For spin $1/2$ the swap is $P_{rs}=2\mathbf S^r\cdot\mathbf S^s+\I/2$. With $P_{\mathrm{cyc}}\ket{a,b,c}=\ket{c,a,b}$ we have $P_{\mathrm{cyc}}=P_{AB}P_{BC}$. The sign of the chirality term follows from $[S_i^B,S_j^B]=i\sum_k\epsilon_{ijk}S_k^B$, since
\[
    [\mathbf S^A\cdot\mathbf S^B,\mathbf S^B\cdot\mathbf S^C] =i\sum_{i,j,k}\epsilon_{ijk}S_i^A S_k^B S_j^C =-i\sum_{i,j,k}\epsilon_{ijk}S_i^A S_j^B S_k^C=-i\chi.
\]
Thus
\begin{equation}
    P_{\mathrm{cyc}}-P_{\mathrm{cyc}}^\dagger =4[\mathbf S^A\cdot\mathbf S^B,\mathbf S^B\cdot\mathbf S^C] =-4i\chi.
    \label{sm:cycle_chirality}
\end{equation}
Since $P_{\mathrm{cyc}}^3=\I$, each eigenvalue has the form $\zeta^k$ with $\zeta=e^{2\pi i/3}$ and $k=0,\pm1$. The corresponding projectors
\[
    E_k=\frac13\sum_{j=0}^2\zeta^{-kj}P_{\mathrm{cyc}}^j \quad\text{satisfy}\quad P_{\mathrm{cyc}}E_k=\zeta^k E_k, \qquad \chi E_k=\frac{i}{4}(\zeta^k-\zeta^{-k})E_k=-\frac{\sqrt3}{4}kE_k.
\]
With $\hbar=1$ and $\theta=\sqrt3\kappa\tau/4$, the interaction therefore gives $e^{-i\kappa\tau\chi}E_k=e^{ik\theta}E_k$. Omitting the global phase from $H^r=\mathbbm{1}^r$ and collecting powers of $P_{\mathrm{cyc}}$ gives
\begin{equation}
    \begin{aligned}
        U&=E_0+e^{i\theta}E_1+e^{-i\theta}E_{-1} =c_0\I+c_+P_{\mathrm{cyc}}+c_-P_{\mathrm{cyc}}^\dagger,\\
        c_0&=\frac{1+2\cos\theta}{3},\qquad c_\pm=\frac{1-\cos\theta}{3}\pm\frac{\sin\theta}{\sqrt3}.
    \end{aligned}
    \label{sm:propagator}
\end{equation}
The real coefficients satisfy $c_0^2+c_+^2+c_-^2=1$. With $q=|c_+|^2$ and $r=|c_-|^2$, the difference between the two weights is $q-r=(c_+-c_-)(c_++c_-)=4(1-\cos\theta)\sin\theta/(3\sqrt3)$.

\subsection{Collinear transfer moments and the weak-driving limit}
\label{sm:collinear_weak}

For a common $z$ axis, the initial readings are $n^A,n^B,n^C=\pm1/2$. If both orientations are present, the identity and the two cycles give three distinct outcomes. The cycles transfer $n^C-n^A$ and $n^B-n^A$ into $A$ with probabilities $q$ and $r$. For a fully polarized state all three amplitudes lead to the same unchanged state, so the transfer vanishes. Thus, for either type of initial state,
\[
    \sum_{\boldsymbol m} T_{\boldsymbol m\boldsymbol n}\,\phi(\gamma)^k =q(n^C-n^A)^k+r(n^B-n^A)^k,\qquad k=1,2.
\]
The Gibbs weights $e^{-\beta^r n^r}/[2\cosh(\beta^r/2)]$ give $u^r=\avg{n^r}=-\tfrac12\tanh(\beta^r/2)$. Since $(n^r)^2=1/4$ and the initial readings are independent, $\avg{(n^j-n^A)^2}=1/2-2u^j u^A$ for $j=B,C$. Averaging over $\boldsymbol n$ gives
\begin{equation}
    \begin{aligned}
        \avg{\phi}&=q(u^C-u^A)+r(u^B-u^A),\\
        \avg{\phi^2}&=q(1/2-2u^A u^C)+r(1/2-2u^A u^B).
    \end{aligned}
    \label{sm:collinear_moments}
\end{equation}
When all $\beta^r$ are of order $\epsilon$, $u^r=-\beta^r/4+O(\epsilon^3)$. Equation~\eqref{sm:collinear_moments} and $\Var[\phi]=\avg{\phi^2}-\avg{\phi}^2$ then give
\begin{equation}
    \avg{\phi}=\frac{q(\beta^A-\beta^C)+r(\beta^A-\beta^B)}{4} +O(\epsilon^3),\qquad \Var[\phi]=\frac{q+r}{2}+O(\epsilon^2).
    \label{sm:weak_moments}
\end{equation}
Since the common-axis records conserve total $S_z$, cycling the labels in Eq.~\eqref{sm:weak_moments} gives
\[
    \Sigma=\sum_r\beta^r\avg{\Delta S_z^r}=\frac14\sum_{\mathrm{cyc}}\beta^A \big[q(\beta^A-\beta^C)+r(\beta^A-\beta^B)\big]+O(\epsilon^4),
\]
where the cyclic sum runs over $(A,B,C)$, $(B,C,A)$ and $(C,A,B)$. Multiplication by $\beta^r=O(\epsilon)$ raises the cubic remainder to fourth order. The two sums coincide at quadratic order,
\[
    \sum_{\mathrm{cyc}}\beta^A(\beta^A-\beta^C) =\sum_{\mathrm{cyc}}\beta^A(\beta^A-\beta^B) =\sum_{j=A,B,C}(\beta^j)^2-\sum_{j<k}\beta^j\beta^k =\frac12\sum_{j<k}(\beta^j-\beta^k)^2.
\]
Thus the dependence on $q-r$ cancels at order $\epsilon^2$, leaving
\begin{equation}
    \Sigma=\frac{q+r}{8}\sum_{j<k}(\beta^j-\beta^k)^2+O(\epsilon^4).
    \label{sm:weak_entropy}
\end{equation}
In Fig.~\ref{fig:collinear}(b), $\theta=\pi/3$ gives $q=4/9$ and $r=1/9$. For $(\beta^A,\beta^B,\beta^C)=\epsilon(5,-1,-4)$, we obtain
\[
    \begin{aligned}
        \avg{\phi}&=\frac{9q+6r}{4}\epsilon+O(\epsilon^3) =\frac76\epsilon+O(\epsilon^3),\qquad \Var[\phi]=\frac5{18}+O(\epsilon^2),\\
        \Sigma&=\frac{q+r}{8}(6^2+9^2+3^2)\epsilon^2+O(\epsilon^4) =\frac{35}{4}\epsilon^2+O(\epsilon^4).
    \end{aligned}
\]
Using $R=\Var[\phi]/\avg{\phi}^2$ and $f(\Sigma)\sim2/\Sigma$ gives
\begin{equation}
    R=\frac{10}{49\epsilon^2}+O(1),\qquad \lim_{\epsilon\to0^+}\frac{f(\Sigma)}{R} =\frac{8/35}{10/49}=\frac{28}{25}.
    \label{sm:weak_limit}
\end{equation}
For each of the six states with both orientations, exchanging endpoints interchanges $q$ and $r$. The conditional relative entropy in Eq.~\eqref{sm:directional_comparison} is $q\ln(q/r)+r\ln(r/q)=(q-r)\ln(q/r)$. All eight states become equally likely as $\epsilon\to0^+$, so $\Sigma_*\to(6/8)(1/3)\ln4=(\ln2)/2$ and
\[
    \frac{f(\Sigma+\Sigma_*)}{R}\sim\frac{49}{10}\,f\bigl((\ln 2)/2\bigr)\epsilon^2\longrightarrow0.
\]
At $\epsilon=0$ the mean transfer is zero, so both ratios are understood as limits.

\subsection{Tilted-axis transfer and readout under chirality reversal}
\label{sm:tilt}

For $\boldsymbol\lambda^r=\ell^r\mathbf n^r$ with $\ell^r>0$, the eigenstate $\ket{h_{n^r}^r}$ of $\mathcal H^r$ has spin projection $n^r=\pm1/2$ along the unit vector $\mathbf n^r$. Its transverse spin averages vanish, so $\bra{h_{n^r}^r}\mathbf S^r\ket{h_{n^r}^r}=n^r\mathbf n^r$ and $h_{n^r}^r=\ell^r n^r$. Equation~\eqref{sm:diagonal_record} then gives
\begin{equation}
    \Delta\mathbf S^r=(m^r-n^r)\mathbf n^r,\qquad \Delta h^r=\ell^r(m^r-n^r).
    \label{sm:spin_record}
\end{equation}
In Fig.~\ref{fig:noncollinear}(a), $\mathbf n^A=\mathbf n^C=\hat{\mathbf z}$ and $\mathbf n^B=(\sin\alpha,0,\cos\alpha)$. Thus $\phi=m^A-n^A$ and Eq.~\eqref{sm:endpoint_decomposition} gives
\[
    \Delta(\gamma)=\ell^A\big[(m^A-n^A)+(m^B-n^B)\cos\alpha+(m^C-n^C)\big].
\]

At fixed preparation and contact time, $\kappa\to-\kappa$ interchanges $c_+$ and $c_-$ and leaves $c_0$ unchanged. Write $(P_{\mathrm{cyc}})_{\boldsymbol m\boldsymbol n}=\bra{h_{\boldsymbol m}}P_{\mathrm{cyc}}\ket{h_{\boldsymbol n}}$. For $\boldsymbol m\ne\boldsymbol n$, the identity has zero matrix element and
\[
    \begin{aligned}
        T_{\boldsymbol m\boldsymbol n}(\kappa) &=q|(P_{\mathrm{cyc}})_{\boldsymbol m\boldsymbol n}|^2 +r|(P_{\mathrm{cyc}}^\dagger)_{\boldsymbol m\boldsymbol n}|^2 +2c_+c_-\,\operatorname{Re}\!\left[ (P_{\mathrm{cyc}})_{\boldsymbol m\boldsymbol n} (P_{\mathrm{cyc}}^\dagger)_{\boldsymbol m\boldsymbol n}^{*}\right].
    \end{aligned}
\]
The interference term is even in $\kappa$. For $\boldsymbol m=\boldsymbol n$, the two cycle amplitudes are complex conjugates. Interchanging $c_+$ and $c_-$ conjugates the full diagonal amplitude, leaving its modulus unchanged. Thus for every pair of endpoints,
\begin{equation}
    \frac{T_{\boldsymbol m\boldsymbol n}(\kappa)-T_{\boldsymbol m\boldsymbol n}(-\kappa)}{2} =\frac{q-r}{2} \left(|(P_{\mathrm{cyc}})_{\boldsymbol m\boldsymbol n}|^2 -|(P_{\mathrm{cyc}}^\dagger)_{\boldsymbol m\boldsymbol n}|^2\right).
    \label{sm:chiral_transition_difference}
\end{equation}

The initial mean reading is $u^r=\avg{n^r}=-\tfrac12\tanh(\ell^r/2)$. To evaluate Eq.~\eqref{sm:chiral_transition_difference}, apply each cycle separately. Under $P_{\mathrm{cyc}}$, the spin from $A$ is measured at $B$. For fixed $a=n^A$ the conditional mean is
\[
    \sum_{d=\pm1/2}d\,|\langle d_B|a_z\rangle|^2 =\bra{a_z}(\mathbf n^B\cdot\mathbf S)\ket{a_z} =a\cos\alpha.
\]
Averaging gives $u^A\cos\alpha$. In general, a spin moving from $j$ to $k$ gives mean reading $u^j\mathbf n^j\cdot\mathbf n^k$. Applying this rule and Eq.~\eqref{sm:endpoint_decomposition} gives
\[
    \begin{array}{c@{\quad}|@{\quad}c@{\qquad}c}
        &P_{\mathrm{cyc}}&P_{\mathrm{cyc}}^\dagger\\[2pt] \hline
        \rule{0pt}{2.5ex}(\avg{m^A},\avg{m^B},\avg{m^C}) &(u^C,u^A\cos\alpha,u^B\cos\alpha) &(u^B\cos\alpha,u^C\cos\alpha,u^A)\\[2pt]
        \avg{\phi} &u^C-u^A&u^B\cos\alpha-u^A\\[2pt]
        \avg{\Delta} &-\ell^A u^A\sin^2\alpha&-\ell^A u^C\sin^2\alpha
    \end{array}
\]
For example, the forward cycle gives
\[
    \avg{\Delta}_{P_{\mathrm{cyc}}} =\ell^A\big[(u^C-u^A)+(u^A\cos\alpha-u^B)\cos\alpha+(u^B\cos\alpha-u^C)\big] =-\ell^A u^A\sin^2\alpha.
\]
For $O=\phi,\Delta$, multiplying Eq.~\eqref{sm:chiral_transition_difference} by $p_{\boldsymbol n}O(\gamma)$ and summing over both endpoints gives
\[
    \avg{O}^{\mathrm{odd}} =\frac{\avg{O}_\kappa-\avg{O}_{-\kappa}}2 =\frac{q-r}{2}\left(\avg{O}_{P_{\mathrm{cyc}}}-\avg{O}_{P_{\mathrm{cyc}}^\dagger}\right).
\]
The two columns therefore give
\begin{equation}
    \begin{aligned}
        \avg{\phi}^{\mathrm{odd}}&=\frac{q-r}{2}(u^C-u^B\cos\alpha),\\
        \avg{\Delta}^{\mathrm{odd}}&=\frac{\ell^A(q-r)}{2} (u^C-u^A)\sin^2\alpha.
    \end{aligned}
    \label{sm:tilt_odd}
\end{equation}
In Fig.~\ref{fig:noncollinear}(a), $\ell^A=\ln3$ and $\ell^B=\ell^C=\ln(5/3)$ give $(u^A,u^B,u^C)=(-1/4,-1/8,-1/8)$. Taking $\theta=\pi/3$ and $-\pi/3$ in this order and using $q-r=1/3$ at $\theta=\pi/3$ gives
\[
    \avg{\phi}^{\mathrm{odd}}=-\frac{1-\cos\alpha}{48},\qquad \avg{\Delta}^{\mathrm{odd}}=\frac{\ln 3}{48}\sin^2\alpha.
\]

\paragraph{Interference at fixed chirality.}
The two cycles can interfere. The identity contributes only for $\boldsymbol m=\boldsymbol n$, where $\phi=\Delta=0$. Write $(a,b,c)=(n^A,n^B,n^C)$ and $d=m^B$. The common $z$ axis at $A,C$ gives
\[
    \begin{aligned}
        (P_{\mathrm{cyc}})_{\boldsymbol m\boldsymbol n} &=\delta_{m^A,c}\,\langle d_B|a_z\rangle\langle m^C_z|b_B\rangle,\\
        (P_{\mathrm{cyc}}^\dagger)_{\boldsymbol m\boldsymbol n} &=\langle m^A_z|b_B\rangle\langle d_B|c_z\rangle\,\delta_{m^C,a}.
    \end{aligned}
\]
Interference requires $m^A=c$ and $m^C=a$, in which case
\[
    (P_{\mathrm{cyc}})_{\boldsymbol m\boldsymbol n}(P_{\mathrm{cyc}}^\dagger)_{\boldsymbol m\boldsymbol n}^* =\langle d_B|a_z\rangle\langle a_z|b_B\rangle \langle b_B|c_z\rangle\langle c_z|d_B\rangle.
\]
Here the subscripts $B$ and $z$ denote the tilted and common axes. For $\phi=c-a$, the weight is independent of $d$. Completeness gives $\sum_d\langle c_z|d_B\rangle\langle d_B|a_z\rangle=\delta_{ac}$, so the interference contribution vanishes by $(c-a)\delta_{ac}=0$.

For $\Delta$, the changes at $A$ and $C$ cancel, leaving $\Delta=\ell^A(d-b)\cos\alpha$. Only $d=-b$ contributes. For either choice of $b$, the spinors in Sec.~\hyperref[sm:conservation]{S1C} give
\[
    \langle d_B|a_z\rangle\langle a_z|b_B\rangle=-a\sin\alpha, \qquad \langle b_B|c_z\rangle\langle c_z|d_B\rangle=-c\sin\alpha \qquad(d=-b).
\]
The overlap product is therefore $ac\sin^2\alpha$. Since $d-b=-2b$ and the initial readings are independent, the interference contribution to $\avg{\Delta}$ is
\[
    2c_+c_-\ell^A\cos\alpha\sin^2\alpha\,\avg{-2abc} =-4c_+c_-\ell^A u^Au^Bu^C\cos\alpha\sin^2\alpha.
\]
Adding the two cycle contributions with weights $q$ and $r$ gives
\begin{align}
    \avg{\phi} &=q(u^C-u^A)+r(u^B\cos\alpha-u^A), \label{sm:tilt_full_current}\\
    \avg{\Delta} &=-\ell^A\sin^2\alpha \left[q u^A+r u^C+4c_+c_-u^A u^B u^C\cos\alpha\right].
    \label{sm:tilt_full_delta}
\end{align}

\end{document}